 \documentclass[review,3p]{elsarticle}

\usepackage{amssymb}
\usepackage{amsmath, nccmath}
\usepackage{lipsum}

\usepackage[normalem]{ulem}
\usepackage{color}
\usepackage{float}

\usepackage{lineno}
\usepackage{microtype}
\usepackage{hyperref}
\renewcommand{\epsilon}{\varepsilon}

\journal{NIM-A}
\begin{document}

\begin{frontmatter}



\title{Light production by charged particles in YS-2 WLS fibers}



\author[a]{M.~Danilov\corref{correspondingauthor}} 
\author[a,b]{V.~Rusinov}
\cortext[correspondingauthor]{Corresponding author: danilov@lebedev.ru}


\affiliation[a]{organization={Lebedev Physical Institute of the Russian Academy of Sciences}, addressline={Leninskiy avenue 53, Moscow, 119991, Russia}}
\affiliation[b]{organization={National Research Center ``Kurchatov Institute''}, addressline={Akademik Kurchatov square 1, Moscow, 123182, Russia}}

\begin{abstract}
Wavelength shifting (WLS) fibers are widely used in particle physics for light transportation from scintillators to photo-detectors. 
It was recently observed that charged particles directly produce light in Y11 WLS fibers. This study demonstrates that charged particles also produce light directly in YS-2 WLS fibers. The ratio of light yields produced by charged particles in the YS-2 and Y11 fibers is $0.75\pm0.12$. Light produced directly by charged particles in YS-2 fibers should be taken into account in advanced detector simulations.
 
\end{abstract}


\end{frontmatter}




\section{Introduction}

Wavelength shifting (WLS) fibers are widely used in particle physics and other applications for light transportation from scintillators to photo-detectors. For example, about 29~km of YS-2 WLS fibers were used in the DANSS detector upgrade~\cite{DANSS:2021raa}. Previously, light produced directly by charged particles in WLS fibers was not considered in simulations. However, it was discovered recently that charged particles produce a sizable amount of light in Y11 WLS fibers~\cite{Alekseev:2026muh}. Since YS-2 WLS fibers are also widely used in detectors, it is important to measure light production by charged particles in such fibers as well.  
Such measurements were performed using a radioactive beta-source. They are presented in the next section.    

\section{Measurements of light yield produced in YS-2 WLS fibers by electrons from a radioactive source}

\begin{figure}[!htb]
\centering
\includegraphics[width=0.5\textwidth]{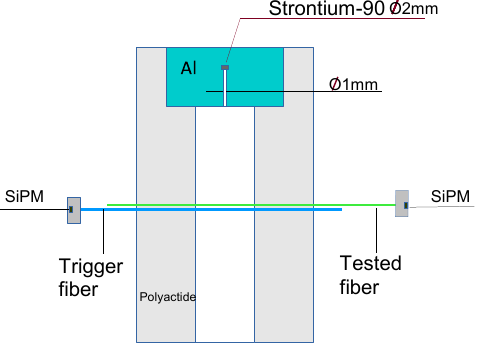}
\caption{\label{fig:Setup} Setup for fiber LY measurements using a $^{90}Sr$ radioactive source (not to scale).}
\end{figure}

The light yield (LY) produced in WLS fibers by electrons from a $^{90}$Sr radioactive source was measured using a trigger from a scintillating fiber. A sketch of the setup 
is shown in Fig.~\ref{fig:Setup}. A 4~mCi $^{90}$Sr radioactive source was placed in an 8~mm long aluminum collimator with a 1~mm diameter hole. The collimator was placed in a 3D printed polyactide support structure with a 10~mm diameter hole and slots for two fibers perpendicular to the collimator hole.  The slot for the trigger fiber  had a diameter of 1~mm, while the slot for  tested fibers had a diameter of 1.2~mm. 
The distance between the surface of the radioactive source and a tested fiber was 22~mm. The trigger scintillating fiber (a single clad 1~mm diameter BCF-12) was placed behind the tested fiber. The trigger fiber was painted with black paint to prevent cross-talk with the studied fiber. LY produced by electrons in the 1.2~mm diameter double clad Kuraray YS-2 WLS fibers was compared with the LY produced in the 1.2~mm diameter double clad Kuraray WLS fiber Y11(200)MS. 

\begin{figure}[!htb]
\centering
\includegraphics[width=0.5\textwidth]{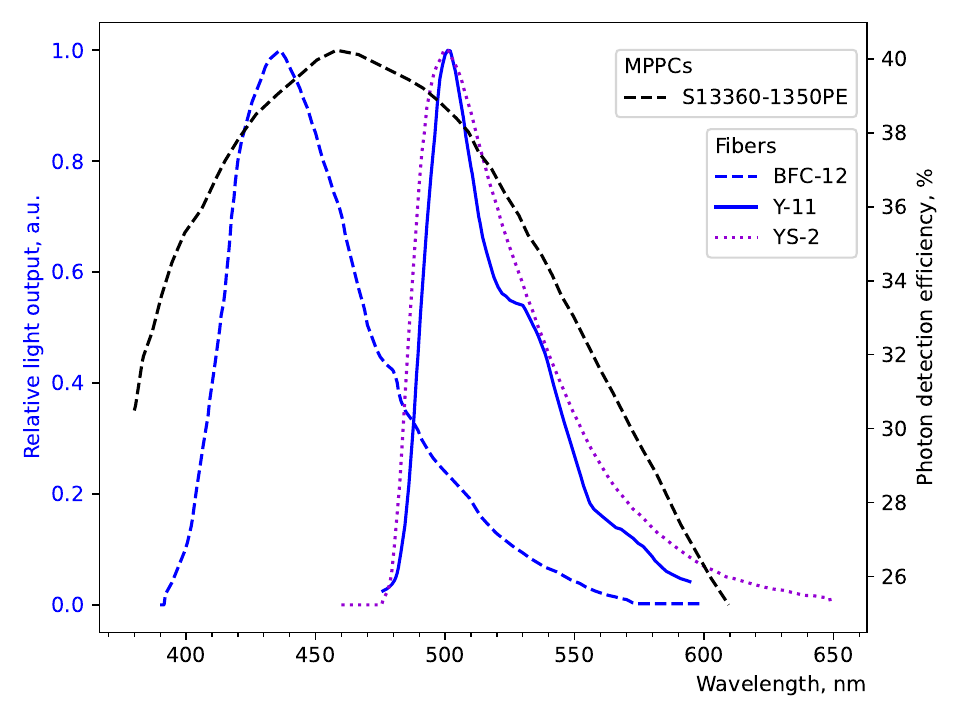}
\caption{\label{fig:spectra} 
Emission spectra of BCF-12 (dashed blue curve), Y11 (solid blue curve), and YS-2 (dotted magenta curve) fibers and the SiPM efficiency(dashed black curve).
}
\end{figure}

The trigger and tested fibers were read out with SiPMs (Hamamatsu MPPC S13360-1350PE at 4~V over-voltage) and digitized using a 16-channel 12-bit ADC~\cite{IHEP_ADC} with a sensitivity of 0.25~pC/bin. The SiPM cross-talk was 5\%. The cross-talk determination method was described in~\cite{Balagura:2005gh}. One photo-electron (p.e.) corresponded to about 60 ADC counts. 
A preamplifier with 4 times larger amplification and smaller noise was used in this study compared to~\cite{Alekseev:2026muh}.
All tested fibers were read out with the same SiPM.  The trigger and tested fibers were air coupled to SiPMs.
The fibers had a  length of about 20~cm. The trigger threshold was 7 p.e. All tested fibers had a 1.2~mm diameter. The measurements were performed at a room temperature of about 22~$^{\circ}$C. The emission spectra of the BCF-12, Y11, and YS-2 fibers are shown in Fig.~\ref{fig:spectra} together with the SiPM efficiency.

\begin{figure}[!htb]
\centering
\includegraphics[width=0.5\textwidth]{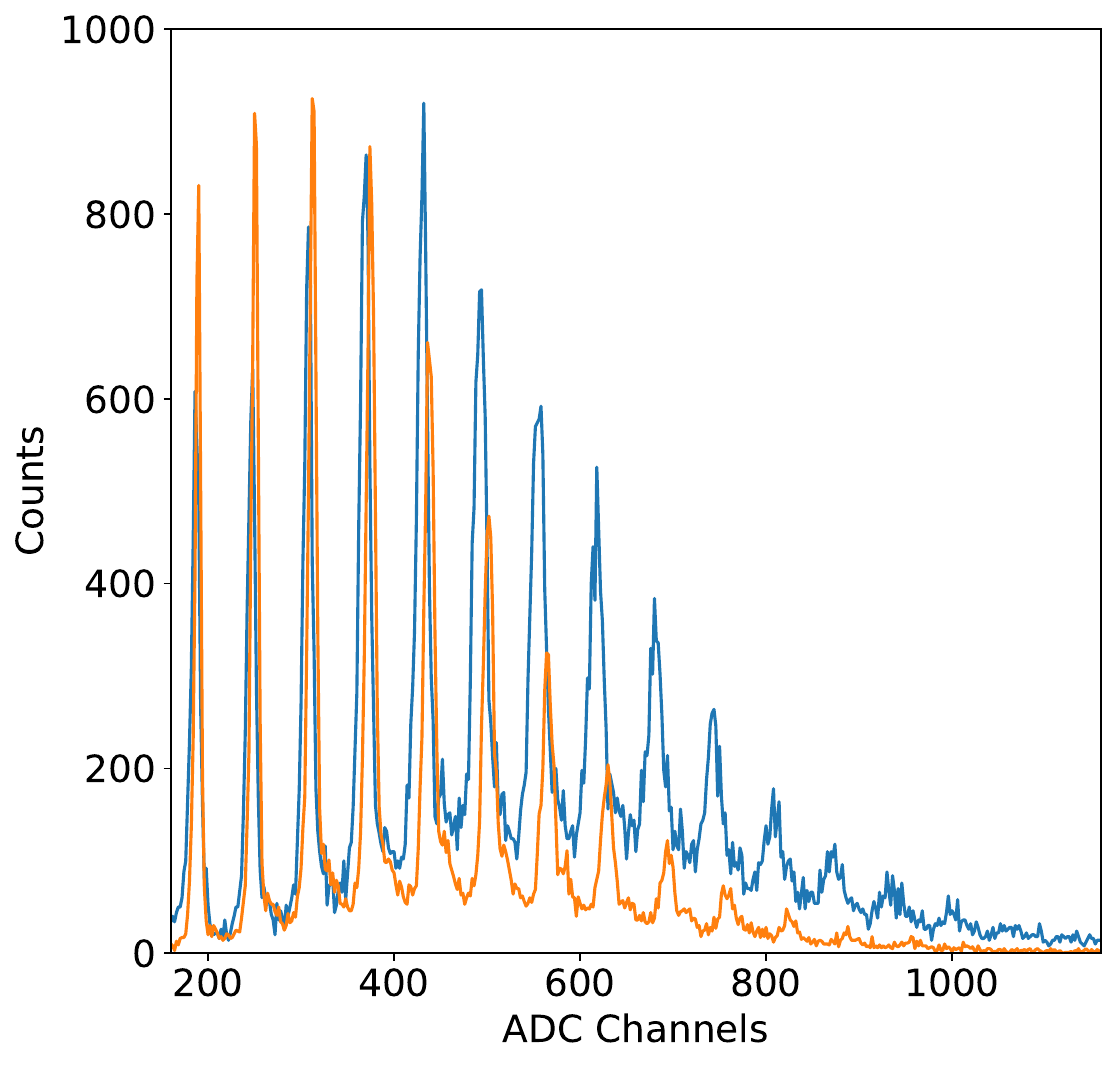}
\caption{\label{fig:fibers}  Light yield of YS-2 (orange) and Y11 (blue) WLS fibers from a triggered $^{90}$Sr radioactive source. Spectra are shown above the pedestal peak.}
\end{figure}

Figure~\ref{fig:fibers} shows the raw amplitude spectra for Y11 and YS-2 WLS fibers. They were then  corrected for slightly different SiPM gain and pedestal values to obtain the signals expressed in SiPM pixels. The number of p.e. is 5\% smaller than the number of pixels. The average number of pixels detected using the YS-2 fiber is clearly smaller than the average number of pixels detected using the Y11 fiber.  

Since the amount of detected light depends on the quality of the fiber polishing and the overall reproducibility of the results, the measurements were performed for 4 samples of YS-2 and 4 samples of Y11 fibers using both ends of each fiber. The results are shown in Table~\ref{tab:all_angles}. 

\begin{table}[htbp]
\centering
\caption{\label{tab:all_angles} Average LY in SiPM pixels for 4 samples of YS-2 and Y11 WLS fibers.}
\smallskip
\begin{tabular}{|c|c|c|c|c|}
\hline
Sample N & YS-2 & YS-2 far end &Y11&Y11 far end\\
\hline
1 & 5.02  & 4.85 & 6.78  & 5.47 \\
2 &  3.76  & 5.15    & 6.89  & 5.57  \\
3 & 4.78   & 3.92  & 7.04      & 5.21  \\
4 & 4.33      & 5.07     & 5.64    & 6.34  \\
\hline
\multicolumn{1}{|c|}{Average}&
\multicolumn{2}{c|}{4.61$\pm0.54$}&
\multicolumn{2}{c|}{6.12$\pm0.70$}\\
\hline
\end{tabular}
\end{table}

The spread between measurements of the same fiber type was interpreted as the measurement error. The LY in YS-2 (Y11) fibers was 4.61$\pm0.54$ (6.12$\pm0.70$) pixels. The average values were calculated starting from the first pixel since the number of events with zero pixels was hard to estimate. The majority of entries with no signal are due to tracks that cross the trigger fiber but do not cross the tested fiber. However, this changes the average value very little.
For example, if
the number of entries with zero pixels is equal to the number of entries with one pixel, one gets about 5\% smaller average value.  The ratio of LY  in YS-2 and Y11 WLS fibers is (0.75$\pm0.12$)\%.    

\section{Conclusions}

Charged particles directly produce sizable light signals in the Kuraray YS-2 1.2~mm diameter WLS fibers, although they are 25\% smaller than those in Y11(200)MS 1.2~mm diameter WLS fibers. This effect should be taken into account in advanced detector simulations. For example, it is planned to take this effect into account in  Monte Carlo simulations of the new scintillator counters of the DANSS experiment~\cite{DANSS:2021raa}. The LY in Y11(200) WLS fibers is about 1200 photons per MeV~\cite{Alekseev:2026muh}. The emission spectra of the YS-2 and Y11 fibers are very similar (see Fig.~\ref{fig:spectra}). Therefore, the ratio of the number of produced photons in the two fiber types is equal to the ratio of the  produced number of photo-electrons ($0.75\pm0.12$). Thus, the LY in the Kuraray YS-2 WLS fibers is about  900 photons per MeV.

\section*{Acknowledgments}
The authors are grateful to A.Kobyakin, A.Krapiva, E.Samigullin, N.Skrobova, and E.Tarkovsky for discussions and their help in the manuscript preparation.


\bibliographystyle{elsarticle-num} 
\bibliography{example}


\end{document}